\documentclass[final,5p,times,twocolumn]{elsarticle}
\usepackage{amsmath,amssymb,booktabs,graphicx,xcolor,natbib}
\biboptions{sort&compress}
\usepackage[colorlinks=true,linkcolor=blue,citecolor=blue,urlcolor=blue]{hyperref}
\graphicspath{{repo/paper/figures/}}
\makeatletter\def\ps@pprintTitle{\let\@oddhead\@empty\let\@evenhead\@empty\let\@oddfoot\@empty\let\@evenfoot\@oddfoot}\makeatother

\newcommand{\dd}{\mathrm{d}}
\newcommand{\ii}{\mathrm{i}}
\newcommand{\ee}{\mathrm{e}}
\newcommand{\kk}{\mathbf{k}}
\newcommand{\rr}{\mathbf{r}}
\newcommand{\qq}{\mathbf{q}}
\newcommand{\QQ}{\mathbf{Q}}
\newcommand{\pp}{\mathbf{p}}
\newcommand{\hk}{\hat{\mathbf{k}}}
\newcommand{\hq}{\hat{\mathbf{q}}}
\newcommand{\hr}{\hat{\mathbf{r}}}
\newcommand{\RR}{\mathbf{R}}
\newcommand{\Rea}{\operatorname{Re}}

\begin{document}
\begin{frontmatter}

\title{Three-dimensional proton--proton femtoscopy: direction dependence of final-state-interaction effects}

\author[elte]{M\'arton Nagy}
\author[elte]{M\'at\'e Csan\'ad\corref{cor1}}
\cortext[cor1]{Corresponding author}
\ead{csanad@elte.hu}
\address[elte]{ELTE E\"otv\"os Lor\'and University, Institute of Physics and Astronomy, P\'azm\'any P\'eter s\'et\'any 1/A, H-1117 Budapest, Hungary}

\begin{abstract}
Femtoscopic correlations are used to measure the space--time structure of the particle-emitting source and to study the strong interaction between hadrons.
For identical pions, three-dimensional measurements are common, and they resolve the shape of the source and the duration of the emission.
Proton--proton femtoscopy at high energies would give the same information for baryons, but so far it has been one-dimensional. The reason is that the Coulomb and strong final-state interactions shape the $pp$ correlation function, so a three-dimensional fit needs both of them at every point of the relative-momentum space and for every trial source.
In this Letter, we give this correlation function, $C(Q_{\rm out},Q_{\rm side},Q_{\rm long})$ with both interactions, for L\'evy-stable sources (Gaussian sources included) with any scale matrix, including the cross terms.
In partial waves, the strong--Coulomb interference term depends on the direction of the relative momentum only through the Legendre moments of the source about that direction.
In Fourier space, all master integrals become one-dimensional integrals with kernels that do not depend on the source. The correlation function on $10^5$ bins then takes 6--10~ms on one CPU core, and it agrees with independent calculations to about $10^{-4}$.
For a typical source at pair-rest-frame momenta $k=30$--$60$~MeV/$c$, the out--side difference of the strong--Coulomb interference term is similar in size to that of the quantum-statistical term, and at $k\ge40$~MeV/$c$ it is larger.
For this reason, approximations that use angle-averaged final-state-interaction terms, even together with the exact three-dimensional quantum-statistical term, deviate from the full result by up to about 2\% for transverse pair velocities $\beta_T\le0.7$, and by 3--4\% at $\beta_T=0.9$.
We also provide a ready-to-use software package.
\end{abstract}

\end{frontmatter}

\section{Introduction}\label{sec:intro}
Femtoscopy measures the size and shape of the particle-emitting source in space and time, using two-particle momentum correlations.
For identical pions and kaons, the correlation function is routinely measured in three dimensions, as a function of the out, side and long components of the relative momentum \cite{Pratt:1986cc,Bertsch:1988db}.
Its shape is usually described well by Gaussian sources or, more generally, by L\'evy-stable sources, which include the Gaussian as the special case $\alpha=2$. Measured values of the index $\alpha$ lie between about 1 and 2 \cite{PHENIX:2017ino,NA61SHINE:2023qzr,CMS:2023xyd}, also in three-dimensional analyses \cite{Kurgyis:2018zck}.
For protons, femtoscopic analyses at high energies are one-dimensional \cite{STAR:2015kha,ALICE:2018ysd,ALICE:2025wuy}. At intermediate energies, longitudinal and transverse two-proton correlation functions were compared to separate the source size from the emission duration \cite{Lisa:1993zz,Lisa:1994zz}.
The difficulty in three dimensions is the final-state interaction. The Coulomb and strong interactions dominate the $pp$ correlation function, so they must be calculated at every point of the three-dimensional relative-momentum space, and for every source that is tried in a fit.
Ref.~\cite{Kisiel:2025jbg} showed that a three-dimensional $pp$ analysis is possible with the statistics of current heavy-ion experiments. That study used a Gaussian source and Monte Carlo weights, and one point of its fit grid took less than two minutes.
A fit with a minimiser evaluates the correlation function for thousands of trial sources, with all radii and cross terms free. Already for a Gaussian source, this needs a calculation that is faster by orders of magnitude.

In our previous work~\cite{Kincses:2019rug}, we wrote the correlation function with Coulomb and $s$-wave strong interactions for L\'evy sources, and therefore also for Gaussian ones, in terms of four master integrals.
In Refs.~\cite{Nagy:2023zbg,Nagy:2026fft}, we turned the two Coulomb integrals into Fourier-space integrals, first for spherical and then for non-spherical sources.
In Ref.~\cite{NFKC:general}, we did the same for all four integrals, averaged over the direction of the relative momentum, and provided a ready-to-use software package~\cite{SCFcode}.

In this Letter, we give the three-dimensional $pp$ correlation function for L\'evy sources with any index $0<\alpha\le2$ (the Gaussian included) and any scale matrix.
The calculation takes a few milliseconds for $10^5$ bins, which is fast enough to fit all source parameters directly.

The structure of this Letter is as follows.
First, in Section~\ref{sec:formalism}, we show that the master formula of Ref.~\cite{NFKC:general} is valid at a fixed relative momentum, not only after an average over its direction.
Second, in Section~\ref{sec:partialwaves}, we write its strong-interaction terms in partial waves, which separates their direction dependence.
Third, in Section~\ref{sec:fourier}, we turn the result into one-dimensional Fourier-space integrals that are fast enough for fits, and in Section~\ref{sec:validation} we test them.
In Section~\ref{sec:results}, we show how large the direction dependence is, and what it means for data analysis.
Section~\ref{sec:summary} summarises our results and gives an outlook.
The derivations and checks that we only summarise here are given in the supplementary material~\cite{supp}.
We implemented the method in a ready-to-use software package~\cite{SCF3Dcode}.

\section{The correlation function at fixed relative momentum}\label{sec:formalism}
We use $\hbar=c=1$.
In this section, we first define the kinematics and the source. Then we show that the master formula of our previous work~\cite{NFKC:general} is valid at every point of the three-dimensional relative-momentum space.

\paragraph{Kinematics}
In the longitudinally comoving system (LCMS), we use the out, side and long components of $\QQ=\pp_1-\pp_2$.
The pair moves along the out axis with velocity $\beta_T$, and $\gamma_T=(1-\beta_T^2)^{-1/2}$.
Since the two protons have equal masses, their four-momenta satisfy $(p_1+p_2)\cdot(p_1-p_2)=0$. In the LCMS this gives $E_1-E_2=\beta_TQ_{\rm out}$ for their energy difference.
The boost to the pair rest frame (PCMS) therefore changes the out component to $\gamma_T(Q_{\rm out}-\beta_T^2Q_{\rm out})=Q_{\rm out}/\gamma_T$, and it does not change the side and long components.
The PCMS momentum of either proton is thus
\begin{equation}
\kk=\Big(\frac{Q_{\rm out}}{2\gamma_T},\,\frac{Q_{\rm side}}{2},\,\frac{Q_{\rm long}}{2}\Big),\qquad
\eta=\frac{1}{ka_B},
\label{eq:kpcms}
\end{equation}
with $k=|\kk|$, $\hk=\kk/k$, and $a_B=57.640$~fm for $pp$.

\paragraph{Source}
In the LCMS, the pair source is a three-dimensional L\'evy distribution with index $0<\alpha\le2$,
\begin{equation}
f_{\rm LCMS}(\qq)=\ee^{-(\qq^T\RR^2\qq)^{\alpha/2}},\quad
\RR^2=\begin{pmatrix}R_{\rm out}^2&R_{\rm os}^2&R_{\rm ol}^2\\R_{\rm os}^2&R_{\rm side}^2&R_{\rm sl}^2\\R_{\rm ol}^2&R_{\rm sl}^2&R_{\rm long}^2\end{pmatrix}.
\label{eq:levy3d}
\end{equation}
If the protons are emitted at equal LCMS times, the boost to the PCMS multiplies the out component of their relative coordinate by $\gamma_T$, and it does not change the side and long components.
From now on, $\rr$ denotes the relative coordinate in the PCMS, and $D(\rr)$ the PCMS source.
The Fourier transform of $D$ is therefore the LCMS transform with the out component multiplied by $\gamma_T$:
\begin{equation}
f(\qq)\equiv\int\dd^3r\,D(\rr)\,\ee^{-\ii\qq\cdot\rr}=f_{\rm LCMS}(\gamma_Tq_{\rm out},q_{\rm side},q_{\rm long}).
\label{eq:fpcms}
\end{equation}
This is again a L\'evy transform. Its scale matrix, $\RR^2_{\rm PCMS}$, is $\RR^2$ with its out row and out column multiplied by $\gamma_T$.
In particular, $f(2\kk)=f_{\rm LCMS}(\QQ)$. The free exchange term, that is, the quantum-statistical term without final-state interactions, is therefore the usual $\exp[-(\QQ^T\RR^2\QQ)^{\alpha/2}]$.
The source may also have an emission duration. We assume that the LCMS emission-time difference does not depend on the spatial separation, and that its characteristic function is $\ee^{-|\omega\tau|^\alpha}$, a L\'evy distribution with the same index. Then $f(\qq)$ gets the extra factor $\exp(-|\gamma_T\beta_T\tau q_{\rm out}|^\alpha)$.
In both cases $f(q\hq)=\exp[-q^\alpha a(\hq)]$, with $a(\hq)=(\hq^T\RR^2_{\rm PCMS}\hq)^{\alpha/2}+|\gamma_T\beta_T\tau\hat q_{\rm out}|^\alpha$.
The finite-range term below needs the source density at the origin. We calculate it by doing the radial integral first:
\begin{align}
D(\mathbf 0)&=\int\frac{\dd^3q}{(2\pi)^3}f(\qq)=\frac{1}{(2\pi)^3}\int\dd\Omega_{\hq}\int_0^\infty\dd q\,q^2\ee^{-q^\alpha a(\hq)}\nonumber\\
&=\frac{\Gamma(3/\alpha)}{2\pi^2\alpha}\,\big\langle a(\hq)^{-3/\alpha}\big\rangle_{\hq},
\label{eq:D0}
\end{align}
where $\langle\cdot\rangle_{\hq}$ is the average over directions.
For $\tau=0$ this average is $\langle(\hq^T\RR^2_{\rm PCMS}\hq)^{-3/2}\rangle_{\hq}=(\det\RR^2_{\rm PCMS})^{-1/2}=(\gamma_T^2\det\RR^2)^{-1/2}$, so Eq.~\eqref{eq:D0} becomes $D(\mathbf 0)=\sqrt{1-\beta_T^2}\,\Gamma(3/\alpha)/[2\pi^2\alpha\,(\det\RR^2)^{1/2}]$.

\paragraph{Correlation function}
As we showed in Ref.~\cite{NFKC:general}, the $pp$ correlation function is
\begin{align}
\frac{C(\kk)-1+\lambda}{\lambda}
&=A_c\Big[I_1(\kk)-\tfrac12I_2(\kk)\Big]\nonumber\\
&+2kA_c\,\Rea\!\big[\ii\,\Gamma(1-\ii\eta)f_c^\ast\,I_4(\kk)\big]\nonumber\\
&+2k^2\ee^{\pi\eta}A_c^2|f_c|^2\,I_3(\kk)-\pi D(\mathbf 0)A_c|f_c|^2d_0.
\label{eq:master}
\end{align}
Here $\lambda$ is the intercept parameter, $A_c=2\pi\eta/(\ee^{2\pi\eta}-1)$ is the Gamow factor, and
\begin{equation}
f_c=\Big[\frac{1}{f_0}+\frac{d_0k^2}{2}-\frac{2}{a_B}\big(\Rea\psi(1+\ii\eta)-\ln\eta\big)-\ii kA_c\Big]^{-1}
\label{eq:fc}
\end{equation}
is the Coulomb-modified singlet scattering amplitude, with the digamma function $\psi$, the singlet scattering length $f_0=7.82$~fm and the effective range $d_0=2.77$~fm.
The master integrals are
\begin{align}
I_1&=\int\!\dd^3r\,D(\rr)\,|M_+(\rr)|^2, & I_2&=\int\!\dd^3r\,D(\rr)\,M_+(\rr)M_-^\ast(\rr),\nonumber\\
I_3&=\int\!\dd^3r\,D(\rr)\,|U_0(r)|^2, & I_4&=\int\!\dd^3r\,D(\rr)\,U_0(r)M_+^\ast(\rr),
\label{eq:Idef}
\end{align}
where $M$ and $U$ are the Kummer and Tricomi confluent hypergeometric functions, $U_0(r)=U(1-\nobreak\ii\eta,2,2\ii kr)$ and $M_\pm(\rr)=M(1-\nobreak\ii\eta,1,\ii(kr\pm\nobreak\kk\cdot\nobreak\rr))$.

Eq.~\eqref{eq:master} is valid at a fixed $\kk$; it does not need an average over $\hk$.
To show this, we write the spatial wave functions of the singlet (S) and triplet (T) states as
\begin{align}
\Psi_{\rm S}=\frac{\varphi(\rr)+\varphi(-\rr)}{\sqrt2}+\sqrt2\,\chi(r),\quad
\Psi_{\rm T}=\frac{\varphi(\rr)-\varphi(-\rr)}{\sqrt2},
\end{align}
where $\varphi$ is the Coulomb wave and $\chi$ is the scattered $s$-wave \cite{NFKC:general}.
The singlet has weight $\frac14$ and the triplet $\frac34$, so
\begin{align}
\tfrac14|\Psi_{\rm S}|^2+\tfrac34|\Psi_{\rm T}|^2
&=\tfrac12|\varphi(\rr)|^2+\tfrac12|\varphi(-\rr)|^2-\tfrac12\Rea[\varphi^\ast(\rr)\varphi(-\rr)]\nonumber\\
&+\tfrac12\Rea\big[\big(\varphi(\rr)+\varphi(-\rr)\big)^\ast\chi(r)\big]+\tfrac12|\chi(r)|^2.
\end{align}
For identical particles $D(-\rr)=D(\rr)$. In the integral with $D$ we can therefore substitute $\rr\to-\rr$ in the terms that contain $\varphi(-\rr)$ alone; this does not change $\chi$, which depends only on $r$. The result is
\begin{align}
&\int\!\dd^3r\,D(\rr)\Big[\tfrac14|\Psi_{\rm S}|^2+\tfrac34|\Psi_{\rm T}|^2\Big]\nonumber\\
&=\int\!\dd^3r\,D(\rr)\Big\{|\varphi(\rr)|^2-\tfrac12\Rea[\varphi^\ast(\rr)\varphi(-\rr)]\nonumber\\
&\quad+\Rea[\varphi^\ast(\rr)\chi(r)]+\tfrac12|\chi(r)|^2\Big\}.
\end{align}
Its four terms are the $I_1$, $I_2$, $I_4$ and $I_3$ terms of Eq.~\eqref{eq:master}.
No step uses an average over $\hk$, and the only property of the source that we used is $D(-\rr)=D(\rr)$.

\section{Partial-wave form of the strong-interaction terms}\label{sec:partialwaves}
Above we have shown that Eq.~\eqref{eq:master} is valid at a fixed $\kk$. In this section, we separate the dependence of its strong-interaction terms on $\hk$. These terms contain only the scattered $s$-wave, so partial waves are the natural tool.
We first expand the source and the Coulomb functions about $\hk$, and then insert these expansions into $I_4$ and $I_3$.

For the source, let $\bar D(r,\mu)$ be the average of $D$ over rotations about $\hk$, at fixed $r=|\rr|$ and $\mu=\hr\cdot\hk$. Its Legendre expansion is
\begin{align}
\bar D(r,\mu)&=\sum_{\ell=0,2,4,\dots}D_\ell(r;\hk)\,P_\ell(\mu),\nonumber\\
D_\ell(r;\hk)&=\frac{2\ell+1}{2}\int_{-1}^1\dd\mu\,P_\ell(\mu)\,\bar D(r,\mu),
\label{eq:Dl}
\end{align}
where only even $\ell$ occur, because $D$ is even. The $\ell=0$ coefficient is the angle-averaged source, which we write as $D_s(r)$.
For the Coulomb functions we use $\rho=kr$. Kummer's transformation gives $M_+^\ast(\rr)=\ee^{-\ii\rho}\ee^{-\ii\kk\cdot\rr}M(-\ii\eta,1,\ii(kr+\kk\cdot\rr))$. Apart from the factor $\ee^{-\ii\rho}$ and a normalisation constant, this is the Coulomb scattering wave with $\kk$ replaced by $-\kk$. Its partial-wave expansion therefore gives
\begin{align}
M_+^\ast(\rr)
&=\frac{\ee^{-\ii\rho}\,\ee^{\pi\eta/2}}{\Gamma(1+\ii\eta)}\sum_\ell(2\ell+1)\,\ii^\ell\ee^{\ii\sigma_\ell}\,\frac{F_\ell(\eta,\rho)}{\rho}\,P_\ell(-\mu),
\label{eq:Mpw}
\end{align}
with the Coulomb phase shifts $\sigma_\ell=\arg\Gamma(\ell+1+\ii\eta)$ and the regular Coulomb functions $F_\ell(\eta,\rho)$.
The Tricomi function is related to the incoming $s$-wave $H_0^-=G_0-\ii F_0$, where $G_0$ is the irregular Coulomb function; its complex conjugate, $H_0^+=G_0+\ii F_0$, is the outgoing $s$-wave. The relation $H_0^-=\ee^{-\ii(\rho-\eta\ln2\rho+\sigma_0)}(2\ii\rho)^{1-\ii\eta}U(1-\ii\eta,2,2\ii\rho)$ \cite{DLMF} and $(2\ii\rho)^{-1+\ii\eta}=\ee^{\ii\eta\ln2\rho}\ee^{-\pi\eta/2}/(2\ii\rho)$ give
\begin{equation}
U_0(r)=\ee^{\ii\sigma_0}\ee^{-\pi\eta/2}\,\frac{\ee^{\ii\rho}H_0^-(\eta,\rho)}{2\ii\rho}.
\label{eq:U0}
\end{equation}
Now we insert Eqs.~\eqref{eq:Dl}--\eqref{eq:U0} into $I_4$. The factors $\ee^{-\ii\rho}$ and $\ee^{\ii\rho}$ cancel, and the angular integral is $\int\dd\Omega\,P_\ell(\mu)P_{\ell'}(-\mu)=(-1)^\ell\,4\pi\,\delta_{\ell\ell'}/(2\ell+1)$.
For even $\ell$, $\ii^\ell(-1)^\ell=(-1)^{\ell/2}$. Since $\Gamma(1\pm\ii\eta)=|\Gamma(1+\ii\eta)|\,\ee^{\pm\ii\sigma_0}$, the phase factors combine as $\ee^{\ii\sigma_\ell}\ee^{\ii\sigma_0}/\Gamma(1+\ii\eta)=\ee^{\ii(\sigma_\ell-\sigma_0)}/\Gamma(1-\ii\eta)$. With $\dd^3r=r^2\dd r\,\dd\Omega$ and $r^2/\rho^2=1/k^2$, this gives
\begin{align}
I_4(\kk)
&=\frac{-2\pi\ii}{k^2\Gamma(1-\ii\eta)}\sum_{\ell\ {\rm even}}(-1)^{\ell/2}\ee^{\ii(\sigma_\ell-\sigma_0)}\nonumber\\
&\times\int_0^\infty\!\dd r\,D_\ell(r;\hk)F_\ell H_0^-,
\label{eq:I4pw}
\end{align}
where the Coulomb functions are taken at $(\eta,kr)$.
In $I_3$ only $D_s$ enters, because $U_0$ depends only on $r$, and Eq.~\eqref{eq:U0} gives $4\rho^2|U_0(r)|^2=\ee^{-\pi\eta}|H_0^+|^2$.
We now insert these results into Eq.~\eqref{eq:master}. In the $I_4$ term the factor $\Gamma(1-\ii\eta)$ cancels, and $\ii\cdot(-2\pi\ii)=2\pi$. The two strong-interaction terms of Eq.~\eqref{eq:master} then become
\begin{align}
&\frac{2\pi}{k^2}\int_0^\infty\!\dd r\,\Big\{D_s(r)\Big[\big|F_0+kA_cf_cH_0^+\big|^2-F_0^2\Big]\nonumber\\
&\quad+2\!\!\sum_{\ell=2,4,\dots}\!\!(-1)^{\ell/2}D_\ell(r;\hk)\,F_\ell \Rea\!\big[\ee^{-\ii(\sigma_\ell-\sigma_0)}kA_cf_cH_0^+\big]\Big\}.
\label{eq:pw}
\end{align}
The structure of Eq.~\eqref{eq:pw} is simple.
The first line is the one-dimensional result of our previous work~\cite{NFKC:general} for the angle-averaged source.
The second line contains all of the dependence on $\hk$. It is the interference of the scattered $s$-wave with the Coulomb partial waves with $\ell\ge2$, and each partial wave is weighted with the Legendre moment of the source about $\hk$.
Since $F_\ell\propto\rho^{\ell+1}$ at small $\rho$, the $\ell=2$ term is the largest. It measures the quadrupole moment of the source in the direction of $\kk$, at the distances where $F_2$ is large, that is, beyond its classical turning point $\rho=\eta+(\eta^2+6)^{1/2}\approx2.5$ (for $k=20$--$60$~MeV/$c$).
The $|f_c|^2$ term, the finite-range term and the $\ell=0$ interference term do not depend on $\hk$ at fixed $k$.

\section{Fourier-space evaluation}\label{sec:fourier}
Eq.~\eqref{eq:pw} is written in coordinate space. In a fit, however, the source is given by its Fourier transform $f(\qq)$, and the correlation function must be evaluated at every bin.
In this section, we therefore write all master integrals as one-dimensional Fourier-space integrals, with kernels that do not depend on the source.
We first expand the source in spherical harmonics, then give the strong-interaction and the Coulomb integrals, and finally the computing cost.

\paragraph{Multipole expansion of the source}
We diagonalise the PCMS scale matrix, $\RR^2_{\rm PCMS}=V\,{\rm diag}(R_1^2,R_2^2,R_3^2)\,V^T$, where $R_{1,2,3}$ are the principal radii. Directions in the principal-axis frame are marked with a prime: $\hq'=V^T\hq$ and $\hk'=V^T\hk$.
In this frame $f$ is even in each coordinate, so its expansion in real spherical harmonics contains only even $\ell$ and even $m\ge0$,
\begin{equation}
f(q\hq)=\sum_{\ell,m}f_{\ell m}(q)\,Y_{\ell m}(\hq'),
\label{eq:flm}
\end{equation}
with 15 terms up to $\ell_{\max}=8$, for any values of the cross terms.
With an emission duration, the extra term $|\gamma_T\beta_T\tau q_{\rm out}|^\alpha$ is even under a reflection of the out axis or of any axis perpendicular to it, but not of an axis tilted with respect to it. The symmetry in the principal-axis frame then holds only if the out axis is a principal axis, that is, if $R_{\rm os}^2=R_{\rm ol}^2=0$. The code accepts $\tau>0$ only for a diagonal $\RR^2$.
The Legendre moments of Eq.~\eqref{eq:Dl} follow in two steps. We write $D(\rr)$ as the inverse of Eq.~\eqref{eq:fpcms}, with Eq.~\eqref{eq:flm} and the plane-wave expansion, and then we average over rotations about $\hk$ with the addition theorem of spherical harmonics. The result is
\begin{align}
D_\ell(r;\hk)=\frac{(-1)^{\ell/2}}{2\pi^2}\sum_mY_{\ell m}(\hk')\int_0^\infty\dd q\,q^2f_{\ell m}(q)\,j_\ell(qr).
\label{eq:DlFourier}
\end{align}

\paragraph{Strong-interaction integrals}
Inserting Eq.~\eqref{eq:DlFourier} into Eq.~\eqref{eq:I4pw}, and changing the variables to $\xi=q/(2k)$ and $\rho=kr$, gives
\begin{align}
I_4(\kk)
&=\frac{\ii}{\pi\Gamma(1-\ii\eta)}\sum_{\ell,m}Y_{\ell m}(\hk')\nonumber\\
&\times\int_0^\infty\dd\xi\,\xi\,f_{\ell m}(2k\xi)\,W_4^{(\ell)}(\eta,\xi),
\label{eq:I4mult}\\
W_4^{(\ell)}(\eta,\xi)
&=-8\xi\,\ee^{\ii(\sigma_\ell-\sigma_0)}\nonumber\\
&\times\int_0^\infty\dd\rho\,j_\ell(2\xi\rho)\,F_\ell(\eta,\rho)\,H_0^-(\eta,\rho),
\label{eq:W4l}
\end{align}
where the $\rho$-integral is defined with a convergence factor $\ee^{-\epsilon\rho}$, $\epsilon\to0^+$.
For $\ell=0$ this is the kernel $W_4$ of Ref.~\cite{NFKC:general}, written in radial form.
For the numerical tables we use an equivalent single integral that has no oscillating integrand; the supplementary material derives it.
Since $I_3$ contains only $D_s$, it is the one-dimensional integral $I_3=\int_0^\infty\dd\xi\,\xi f_s(2k\xi)W_3(\eta,\xi)$ of Ref.~\cite{NFKC:general}, where $f_s(q)$ is the average of $f$ over the directions of $\qq$.
For its kernel $W_3$ we use the single-integral form given there, which follows from the Nicholson-type representation of $|H_0^-|^2$ in Ref.~\cite{Brune:2017xja}.

\paragraph{Coulomb integrals}
For $I_1$ and $I_2$ we start from the three-dimensional formulas of our earlier paper~\cite{Nagy:2026fft}.
The same multipole expansion turns them into
\begin{align}
I_1&=1{+}\frac{2\eta}{\pi}\sum_{\ell,m}Y_{\ell m}(\hk')
\int_0^\infty\!\frac{\dd\xi}{\xi}\big[f_{\ell m}(2k\xi){-}\sqrt{4\pi}\delta_{\ell0}\big]W_1^{(\ell)},\label{eq:I12}\\
I_2&=f(2\kk){+}\frac{2\eta}{\pi}\sum_{\ell,m}Y_{\ell m}(\hk')
\int_0^\infty\!\dd\xi\big[f_{\ell m}(2k\xi)W_2^{(\ell)}{-}f_{\ell m}(2k)W_2^{(0)}\big],\nonumber
\end{align}
where the kernels $W_{1,2}^{(\ell)}(\eta,\xi)$ are given in the supplementary material; for $\ell=0$ they are the kernels of Ref.~\cite{NFKC:general}.
The free exchange term $f(2\kk)$ is calculated exactly, so the multipole expansion is truncated only in the final-state-interaction corrections.

\paragraph{Cost}
The kernels depend only on $\eta$, $\xi$ and $\ell$, so they are tabulated only once.
For a given source, the radial integrals are calculated at 40 Chebyshev nodes in $\ln k$. The value of $C$ at a bin then needs only the Chebyshev series, 15 spherical harmonics and the exact $f(2\kk)$.
In a fit the bins do not change, so their $k$ values and Coulomb factors are calculated only once; for a source without cross terms, so are the spherical harmonics.
On one CPU core of a laptop, $C$ on $46^3\approx10^5$ bins then takes 5.6~ms for a diagonal $\RR^2$ and 9.7~ms with cross terms. This includes the 1.5~ms needed to prepare the source, so the correlation function can be computed directly in each step of a fit.
A Minuit2 fit of seven parameters (including $R_{\rm os}^2$) to 27\,000 bins converges in 452 calls and 1.1~s on four cores.

\section{Validation}\label{sec:validation}
In this section, we check the results above against calculations that do not use them. We did this in three independent ways, summarised in Table~\ref{tab:validation}.
First, we calculated the master integrals \eqref{eq:Idef} directly in coordinate space, with arbitrary-precision Kummer and Tricomi functions. We used Gaussian and Cauchy sources, with and without boost and cross terms, and four directions of $\kk$.
Second, we used the fact that rotating $\kk$ is the same as rotating the source. The average of $C(\kk)$ over $\hk$ must therefore equal the one-dimensional result of Ref.~\cite{NFKC:general} with $f_s$ and $D(\mathbf 0)$. The average removes every term with $\ell\ge2$ exactly, so this test checks the $\ell=0$ kernels, $f_s$, $D(\mathbf 0)$ and the finite-range term, but not the direction dependence.
Third, we evaluated Eq.~\eqref{eq:pw} directly in coordinate space with Coulomb functions. This tests the direction dependence of the strong-interaction terms in a different way. The first and the third tests are therefore the ones that check the direction dependence.
Apart from one case discussed below, all differences are at most $1.6\times10^{-4}$, while $C$ changes by up to $0.3$ with the direction of $\kk$ at fixed $k$. The exception is the coordinate-space test with Cauchy sources, where the reference calculation itself limits the comparison.
The largest difference, $1.6\times10^{-4}$ for the boosted Gaussian source, comes from the truncation at $\ell_{\max}=8$. Without the multipole expansion, the direct evaluation of Eq.~\eqref{eq:Idef} in Fourier space agrees with the coordinate-space results to $3\times10^{-5}$ for all Gaussian sources.
The truncation error grows with the anisotropy of the source. When the largest PCMS principal radius is about 3 times the smallest one ($\beta_T=0.9$), the error is $1$--$2\times10^{-3}$ at $\ell_{\max}=8$ and $4$--$9\times10^{-4}$ at $\ell_{\max}=10$.
Finally, in a closure test, a fit of six source parameters, including $R_{\rm ol}^2$, to pseudo-data with Gaussian noise on $16^3$ bins converged in 0.4~s and gave all parameters within $1.8\sigma$ of their true values; the details are in the supplementary material.

\begin{table}[t]
\centering\small
\caption{Largest absolute difference in $C$ ($\lambda=1$) between our result ($\ell_{\max}=8$) and the three validation tests; the Cauchy row is limited by the reference calculation. The sources are listed in the supplementary material.}
\label{tab:validation}
\begin{tabular}{@{}lr@{}}\toprule
Test & $|\Delta C|_{\max}$\\\midrule
Coordinate space, 3 Gaussian sources & $1.6\times10^{-4}$\\
Coordinate space, 3 Cauchy sources & $8\times10^{-4}$\\
Direction average vs.\ 1D, 4 sources & $1\times10^{-5}$\\
Eq.~\eqref{eq:pw}, interference term & $1\times10^{-5}$\\\bottomrule
\end{tabular}
\end{table}

\section{Results}\label{sec:results}
In this section, we use the method to show how large the direction dependence of the final-state-interaction terms is, and what it means for three-dimensional fits.

\subsection{Shape of the correlation function}
\begin{figure*}[t]
\centering
\includegraphics[width=0.9\textwidth]{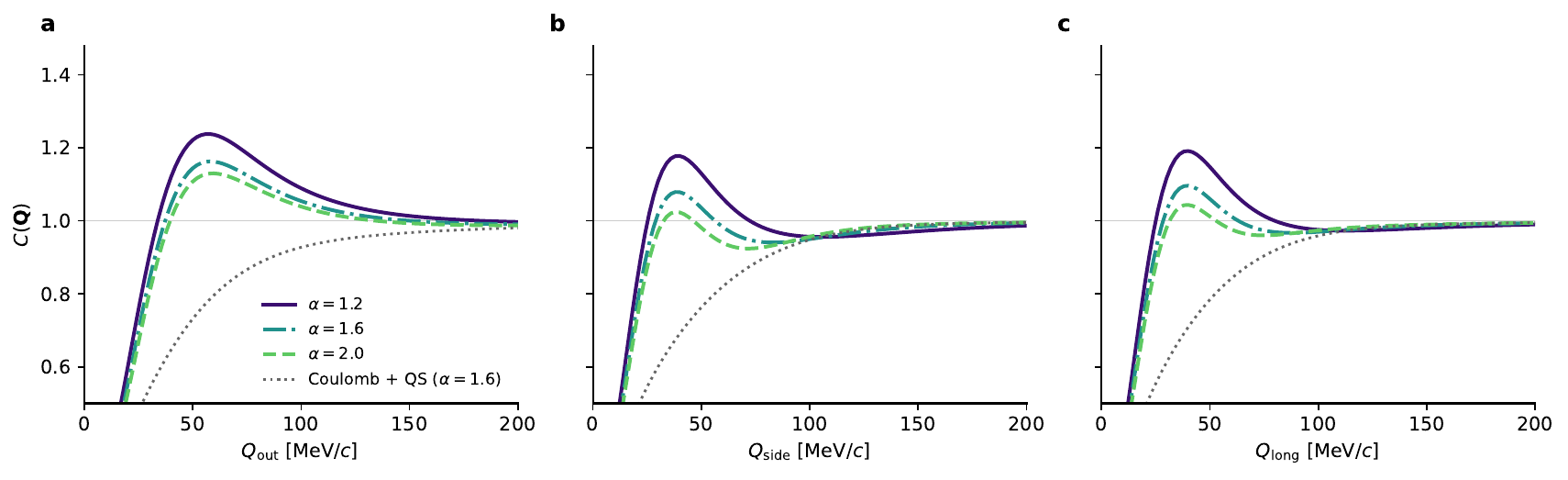}
\caption{$pp$ correlation function along the out (a), side (b) and long (c) axes in the LCMS, for $(R_{\rm out},R_{\rm side},R_{\rm long})=(4.5,3.5,4.0)$~fm, $\beta_T=0.7$, $\lambda=0.7$ and $\alpha=1.2$, $1.6$, $2.0$. Dotted: Coulomb interaction and quantum statistics only ($\alpha=1.6$).}
\label{fig:slices}
\end{figure*}

Figure~\ref{fig:slices} shows $C$ along the three LCMS axes, for an anisotropic source with $\beta_T=0.7$.
Along the side and long axes, the peak is at $Q\approx38$--$40$~MeV/$c$, that is, at $k\approx20$~MeV/$c$.
Along the out axis, the peak is at $Q_{\rm out}\approx58$--$60$~MeV/$c$.
Most of this shift comes from the factor $\gamma_T=1.4$ in $k=Q_{\rm out}/(2\gamma_T)$, which alone would move the peak to about 55~MeV/$c$. The rest comes from the direction dependence of the final-state-interaction terms: along the out axis, the peak is at $k\approx21$~MeV/$c$ instead of 19--20~MeV/$c$.
The height of the peak and the depth of the Fermi--Dirac minimum depend both on the direction and on $\alpha$.

\subsection{Direction dependence of the final-state-interaction terms}
Table~\ref{tab:decomp} splits the difference of $C$ between $\kk$ along the out axis and $\kk$ along the side axis into the terms of Eq.~\eqref{eq:master}.
The free exchange term gives the well-known quantum-statistical difference.
At $k=20$~MeV/$c$, near the peak of $C$, the interference term is almost the same in the two directions, because there its $\ell=2$ part is small. At $k=30$--$60$~MeV/$c$, however, its out--side difference is similar to or larger than that of the free exchange term.
By Eq.~\eqref{eq:pw}, this difference comes almost entirely from the $\ell=2$ moment of the source: at $k=40$~MeV/$c$, the $\ell=2$ part of the interference term is $+0.041$ along out and $-0.037$ along side.
The Coulomb terms $A_cI_1$ and $-\frac12A_c[I_2-f(2\kk)]$ give differences of opposite sign, which partly cancel.
For pions, we found in Ref.~\cite{Nagy:2026fft} that a spherical approximation of the Coulomb correction works well in many cases. For protons this is not so: the direction dependence of the final-state-interaction terms is a part of the signal, and a three-dimensional fit has to describe it.

\begin{table}[t]
\centering\small
\caption{Out-minus-side difference of the terms of Eq.~\eqref{eq:master}, for PCMS radii $(6.05,3.50,4.50)$~fm ($R_{\rm out}=4.32$~fm in the LCMS with $\beta_T=0.7$), $\alpha=2$, $\lambda=1$. The $|f_c|^2$ and finite-range terms do not contribute.}
\label{tab:decomp}
\begin{tabular}{@{}lrrrr@{}}\toprule
$k$ (MeV/$c$) & 20 & 30 & 40 & 60\\\midrule
$A_cI_1$ & $-0.013$ & $-0.028$ & $-0.030$ & $-0.021$\\
$-\frac12A_cf(2\kk)$ & $0.106$ & $0.099$ & $0.049$ & $0.004$\\
$-\frac12A_c[I_2-f(2\kk)]$ & $0.048$ & $0.049$ & $0.028$ & $0.005$\\
interference & $-0.003$ & $0.067$ & $0.078$ & $0.027$\\\midrule
$C_{\rm out}-C_{\rm side}$ & $0.139$ & $0.187$ & $0.126$ & $0.016$\\\bottomrule
\end{tabular}
\end{table}

\subsection{Approximations based on the angle-averaged interaction}\label{sec:approx}
\begin{figure*}[t]
\centering
\includegraphics[width=0.9\textwidth]{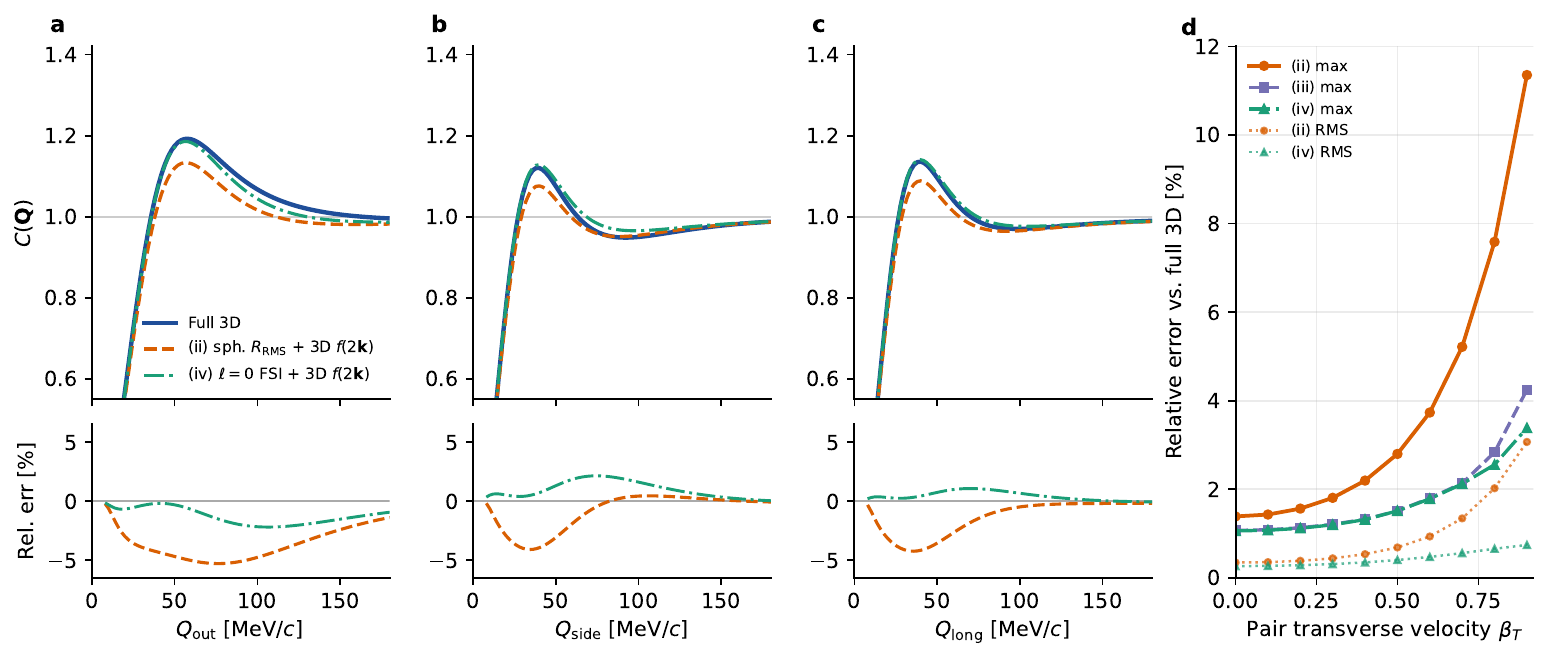}
\caption{Full result compared with approximations (ii) and (iv) of Section~\ref{sec:approx}, for the source of Table~\ref{tab:approx}: (a)--(c) along the LCMS axes at $\beta_T=0.7$, with the relative deviations below; (d) largest relative deviations of approximations (ii)--(iv) and root-mean-square relative deviations of (ii) and (iv) as a function of $\beta_T$.}
\label{fig:approx}
\end{figure*}

A simpler option for a three-dimensional fit would be to take the final-state-interaction terms from the one-dimensional calculation.
We test four such approximations:
(i) a spherical PCMS source in all terms, with radius $[(\gamma_T^2R_{\rm out}^2+R_{\rm side}^2+R_{\rm long}^2)/3]^{1/2}$, which is the analogue of the recipe that we used for pions in Ref.~\cite{Nagy:2026fft};
(ii) as (i), but with the exact free exchange term $f(2\kk)$, and with the exact $D(\mathbf 0)$ of Eq.~\eqref{eq:D0} in the finite-range term;
(iii) as (ii), but with the geometric-mean radius $R_{\rm geom}=(R_1R_2R_3)^{1/3}$ of the PCMS source in the final-state-interaction terms;
(iv) only the $\ell=0$ terms, that is, the final-state-interaction terms of the angle-averaged source, with the exact $f(2\kk)$.
Table~\ref{tab:approx} and Fig.~\ref{fig:approx} show how much they deviate from the full result.
Approximation (iv) leaves out exactly the second line of Eq.~\eqref{eq:pw} and the $\ell\ge2$ parts of $I_1$ and $I_2$.
It still deviates by 1--3.4\% at some bins (0.3--0.7\% root mean square). The deviation is present already at $\beta_T=0$, because the LCMS source is not spherical.
Approximations (iii) and (iv) give similar results: up to $\beta_T=0.7$, their largest deviations agree to within 0.02 percentage points. A sphere with radius $R_{\rm geom}$ in the one-dimensional calculation is therefore about as good as the final-state-interaction terms of the angle-averaged source.
We expect these deviations to matter for current data.
ALICE measured one-dimensional $pp$ source radii in Pb--Pb collisions at $\sqrt{s_{\rm NN}}=5.02$~TeV, with total uncertainties of 2--3\%. In the 0--10\% centrality class alone, this measurement used $1.5\times10^8$ $pp$ and $9\times10^7$ $\bar p\bar p$ pairs with $k<200$~MeV/$c$, and in Run~3 the data rate is about 100 times higher \cite{ALICE:2025wuy}.
The deviations of the approximations are not random from bin to bin; they change smoothly with the direction of $\kk$. They would therefore shift the radii obtained in a three-dimensional fit. We leave the size of this shift, which needs fits to pseudo-data, for future work.

\begin{table}[t]
\centering\small
\caption{Largest relative deviation (\%) of approximations (i)--(iv) from the full result, and root-mean-square deviation of (iv), on the grid $Q_{\rm out},Q_{\rm side},Q_{\rm long}\in\{10,22,\dots,142\}$~MeV/$c$ with $5\le k\le150$~MeV/$c$, for $(R_{\rm out},R_{\rm side},R_{\rm long})=(4.5,3.5,4.0)$~fm, $\alpha=1.4$, $\lambda=0.7$.}
\label{tab:approx}
\begin{tabular}{@{}lccccc@{}}\toprule
$\beta_T$ & (i) & (ii) & (iii) & (iv) & (iv) RMS\\\midrule
0.0 & 2.3 & 1.4 & 1.1 & 1.1 & 0.26\\
0.5 & 3.8 & 2.8 & 1.5 & 1.5 & 0.40\\
0.7 & 5.9 & 5.2 & 2.1 & 2.1 & 0.56\\
0.9 & 10.3 & 11.4 & 4.2 & 3.4 & 0.74\\\bottomrule
\end{tabular}
\end{table}

\subsection{Cross terms and finite-range correction}
\begin{figure}[t]
\centering
\includegraphics[width=\columnwidth]{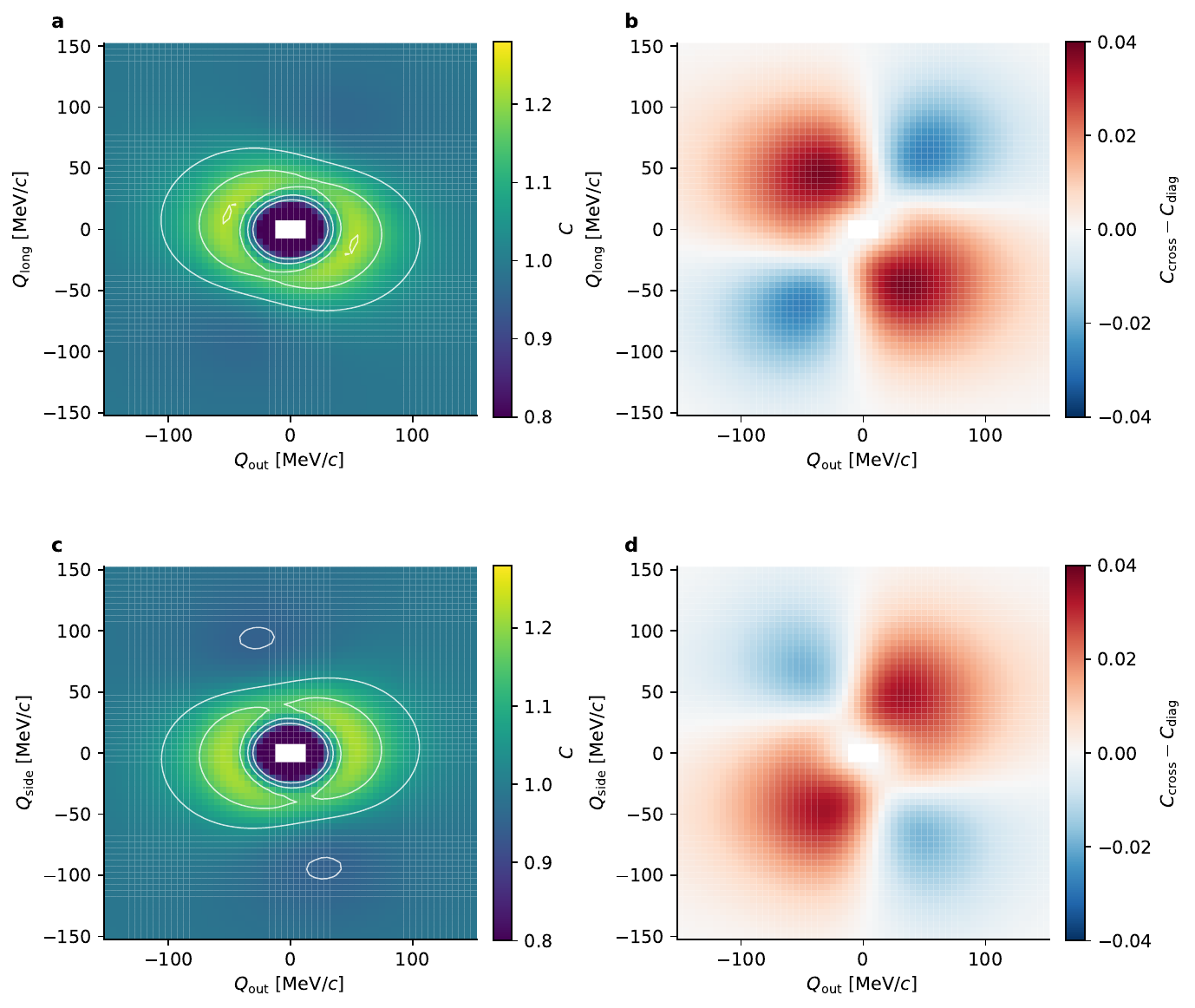}
\caption{$C$ for a source with $R_{\rm os}^2=4$~fm$^2$ and $R_{\rm ol}^2=-6$~fm$^2$ in the $(Q_{\rm out},Q_{\rm long})$ plane at $Q_{\rm side}=0$ (a) and in the $(Q_{\rm out},Q_{\rm side})$ plane at $Q_{\rm long}=0$ (c), and its difference from the same source without cross terms (b, d). Diagonal radii $(4.5,3.5,4.0)$~fm, $\alpha=1.4$, $\lambda=0.7$, $\beta_T=0.65$. The small white region around $\QQ=\mathbf 0$, where $k<5$~MeV/$c$, is left out. White lines in (a) and (c): contours of $C$ at 0.95, 1.05, 1.15 and 1.22.}
\label{fig:cross}
\end{figure}

The cross terms enter only through $\RR^2_{\rm PCMS}$, that is, through $V$ and the principal radii, so they need no new kernels or integrals.
Figure~\ref{fig:cross} shows a source with $R_{\rm os}^2=4$~fm$^2$ and $R_{\rm ol}^2=-6$~fm$^2$. The cross terms tilt the ridge of the strong-interaction peak in the out--long and out--side planes, and they change $C$ by up to $0.04$.

The finite-range term corrects for the use of the asymptotic wave function inside the range of the strong interaction, where only the $s$-wave changes.
Its $\ell=0$ part is the one-dimensional term, with $D(\mathbf 0)$ of Eq.~\eqref{eq:D0}.
Its $\ell\ge2$ parts contain the change of the $s$-wave multiplied by $F_\ell\propto\rho^{\ell+1}$ and by $D_\ell\propto r^\ell$ at small $r$. They are therefore small, and we neglect them.
To check this, we calculated them with the exact $s$-wave of two nuclear potentials \cite{NFKC:general} at $k=10$--$40$~MeV/$c$. They are at most $3.1\times10^{-5}$ for a Cauchy source with principal radii $(4.5,3.0,3.8)$~fm, and $5.1\times10^{-5}$ for a Gaussian source with $(3.0,1.5,2.0)$~fm. Only for a compact Cauchy source with $(3.0,1.5,2.0)$~fm do they reach $1.1\times10^{-4}$ at the peak and $2.5\times10^{-4}$ at $k=40$~MeV/$c$. The $\ell=4$ parts are below $10^{-6}$.
The validity limits of the finite-range term that we found in Ref.~\cite{NFKC:general} therefore remain valid in three dimensions, with $R$ replaced by $R_{\rm geom}$. For principal-radius ratios up to $2.5{:}1{:}1.3$, the limits in $R_{\rm geom}$ are higher by up to about 9\% (supplementary material).

\section{Summary and outlook}\label{sec:summary}
In this Letter, we have given the three-dimensional $pp$ correlation function with Coulomb and $s$-wave strong final-state interactions, for L\'evy sources (the Gaussian included) with any scale matrix.
In partial waves, the strong-interaction part depends on the direction of the relative momentum only through the Legendre moments of the source about that direction, Eq.~\eqref{eq:pw}.
In Fourier space, all master integrals become one-dimensional integrals with kernels that do not depend on the source, Eqs.~\eqref{eq:I4mult}--\eqref{eq:I12}. As a result, $10^5$ bins are evaluated in 6--10~ms on one CPU core, and the results agree with independent calculations to about $10^{-4}$.
For typical sources at $k=30$--$60$~MeV/$c$, the out--side difference of the strong--Coulomb interference term is similar to or larger than that of the quantum-statistical term. For this reason, approximations that use the angle-averaged final-state-interaction terms deviate from the full result by up to a few percent.
Three-dimensional $pp$ femtoscopy, with Gaussian or L\'evy sources, is therefore possible, but it needs the direction-dependent final-state-interaction terms given here.
Our ready-to-use software package, with the scripts that reproduce all figures and tables, is available at Ref.~\cite{SCF3Dcode}.

The natural next step is to find out, with fits to pseudo-data, how much the approximations of Section~\ref{sec:approx} shift the fitted radii, and then to apply the method to measured three-dimensional $pp$ correlation functions.
A fit of seven parameters to 27\,000 bins takes about one second, so we expect such fits, with all source parameters free, to be practical in real analyses.
The method can also be used for neutral pairs. At $\eta=0$, $F_\ell\to\rho j_\ell(\rho)$ and $\sigma_\ell=0$, and the kernel of Eq.~\eqref{eq:W4l} becomes $W_4^{(\ell)}(0,\xi)=-2Q_\ell(\xi+\ii0)$, where $Q_\ell$ is the Legendre function of the second kind.\footnote{The method is not limited to $pp$ pairs. For other pairs with an $s$-wave strong interaction, described by the channels of Ref.~\cite{NFKC:general}, the same steps give a form like Eq.~\eqref{eq:pw}. If the source is even, $D(-\rr)=D(\rr)$, as for the L\'evy sources used here, the direction dependence again comes only from the interference terms with even $\ell\ge2$.}

\section*{Supplementary material}
The supplementary material~\cite{supp} gives the derivations and checks that are only summarised in this Letter.
First, it shows that the average of $C(\kk)$ over the direction of $\kk$ equals the one-dimensional result of Ref.~\cite{NFKC:general}. It then derives a two-dimensional Fourier-space formula for $I_4$, and the Fourier-space forms of $I_1$ and $I_2$.
Next, it reduces the four master integrals to one-dimensional integrals with the kernels $W_{1,2,4}^{(\ell)}$ and $W_3$, including the single-integral form of $W_4^{(\ell)}$ used in the code, and it describes the numerical method and its cost.
Finally, it gives the full validation behind Table~\ref{tab:validation}, and the finite-range correction in three dimensions, with its direction-dependent terms and validity limits.

\section*{Declaration of generative AI and AI-assisted technologies}
During the preparation of this work the authors used the Claude (Anthropic) and the Gemini (Google) large language models to check derivations, to write and test parts of the code, and to edit the text. After using these tools, the authors reviewed the content and edited it wherever it was needed, and take full responsibility for the content of the published article.

\section*{Acknowledgements}
This work was supported by the NKFIH grants NKKP ADVANCED 152097 and 2026-4.1.1-MISSZIÓK-2026-00005. The authors thank B.~Pozsgay for pointing out the single-integral form of $W_3$ and the radial form of $W_4$.

\end{document}